\documentclass[fleqn,usenatbib]{mnras}

\usepackage{newtxtext,newtxmath}
\usepackage{graphicx}	
\usepackage{amsmath}	
\usepackage{array}
\usepackage[normalem]{ulem}
\usepackage[table]{xcolor}
\usepackage{adjustbox}
\usepackage{placeins}
\usepackage{booktabs}
\usepackage{orcidlink}
\usepackage{multirow}

\usepackage[T1]{fontenc}

\DeclareRobustCommand{\VAN}[3]{#2}
\let\VANthebibliography\thebibliography
\def\thebibliography{\DeclareRobustCommand{\VAN}[3]{##3}\VANthebibliography}
\newcommand{\jaavso}{Journal of the American Association of Variable Star Observers}

\usepackage{graphicx}	
\usepackage{amsmath}	

\title[ETVs of DW UMa]{The Eclipse Timing Puzzle of DW UMa: Unstable Multi-Companion Models and a Magnetic-Activity Interpretation}

\author[Sertkan et al.]{%
Sertkan, E.$^{1}$\thanks{E-mail: ezgisertk@gmail.com }\orcidlink{0009-0001-9812-2780},
Ba\c{s}t\"urk, \"O.$^{2,3}$\thanks{E-mail: obasturk@ankara.edu.tr}\orcidlink{0000-0002-4746-0181}
Esmer, E.M.$^{2,3,4}$\orcidlink{0000-0002-6191-459X}
Akar, F.$^{1}$\orcidlink{0000-0003-4419-2908}
G\"uler, B.$^{1}$\orcidlink{0009-0005-5049-5720}\\
$^{1}$\,Ankara University, Graduate School of Natural \& Applied Sciences, Astronomy \& Space Sciences Department,\\ Ziraat Mahallesi {\.I}rfan Ba\c{s}tu\u{g} Caddesi, D{\i}\c{s}kap{\i}, Alt{\i}nda\u{g}, TR-06110, Ankara, T\"urkiye\\
$^{2}$\,Ankara University, Faculty of Science, Astronomy \& Space Sciences Department, Be\c{s}evler, TR-06100, Ankara, T\"urkiye\\
$^{3}$\,Ankara University, Astronomy and Space Sciences Research and Application Center (Kreiken Observatory),\\
{\.I}ncek Bulvar{\i}, Ahlatlıbel, TR-06837,  Ankara, T\"urkiye\\
$^{4}$\,Department of Physics and McDonnell Center for the Space Sciences, Washington University, St. Louis, MO 63130, USA\\
}

\date{Accepted XXX. Received YYY; in original form ZZZ}

\pubyear{\the\year{}}

\begin{document}
\label{firstpage}
\pagerange{\pageref{firstpage}--\pageref{lastpage}}
\maketitle

\begin{abstract}
We present a comprehensive eclipse timing variation analysis of the SW Sextantis-type cataclysmic variable DW Ursae Majoris, utilizing a dataset of 924 primary minimum times spanning over four decades. The dataset combines archival literature times with new ground-based photometry and TESS short-cadence observations. A systematic comparison of 14 progressively nested eclipse timing models identifies a preferred phenomenological description comprising a linear component, a quadratic term, and two periodic components. The quadratic term indicates a secular increase in the orbital period, which we attribute to mass transfer from the secondary towards the primary. A companion-based interpretation of the two cyclic components yields orbital periods of 10.54 and 38.53 years. However, numerical N-body integrations show that the best-fit multi-companion configuration is dynamically unstable, while searches of the surrounding parameter space reveal no stable solutions consistent with the fitted parameters. We therefore evaluated magnetic activity in the M-type donor star as an alternative mechanism. Analyses utilizing the Applegate and Lanza frameworks show that their energetic feasibility depends sensitively on the donor's luminosity and the adopted ETV amplitude. Conversely, applying the Azimuthal Dynamo Wave framework demonstrates that driven changes in the non-axisymmetric quadrupole moment provide a physically viable and energetically consistent explanation for the observed timing modulations.
\end{abstract}

\begin{keywords}
binaries: eclipsing -- stars: individual: DW UMa -- stars: cataclysmic variables -- methods: numerical -- techniques: photometric
\end{keywords}

\section{Introduction}

SW Sextantis (SW Sex) stars represent a high-state subclass of nova-like variables, characterized by the highest mass-transfer rates among cataclysmic variables (CVs) with orbital periods that locate them just above the 2–3 hour period gap \citep{knigge2006, RodriguezGil2007}. This gap is a prominent feature in the CV period distribution, manifesting as a deficit of systems between $P_{orb} \approx 2$ and $3$ hours. The "disrupted magnetic braking" model provides the physical explanation for this feature: as the secondary star becomes fully convective upon reaching the upper edge of the gap, the efficiency of magnetic braking drops abruptly. This causes the donor to shrink within its Roche lobe and temporarily cease mass transfer \citep{rappaport1983,spruit1983}.

The existence of the period gap is fundamentally rooted in the transition between two dominant angular momentum loss (AML) mechanisms. For systems with orbital periods above the gap ($P_{orb} \gtrsim 3$ h), such as the SW Sex subclass, evolution is driven primarily by Magnetic Braking (MB). This process involves the loss of angular momentum via a magnetized stellar wind from the secondary star, which sustains the high mass-transfer rates ($\dot{M} \approx 10^{-9} \text{--} 10^{-8} \, M_{\odot} \text{ yr}^{-1}$) observed in these binaries \citep{rappaport1983}. In contrast, systems below the gap ($P_{orb} \lesssim 2$ h) evolve much more slowly, driven by the emission of Gravitational Radiation (GR).

Because SW Sex stars cluster at the upper boundary of this gap, they represent the final stage of MB-dominated evolution before the magnetic braking "engine" is disrupted. In this regime, the combination of intense mass transfer and high levels of magnetic activity on the secondary star makes these systems ideal candidates for Eclipse Timing Variation (ETV) studies. Interpreting the ETV diagrams, however, is complicated by the extreme mass-transfer rates characteristic of SW Sex stars. Although magnetic braking drives long-term angular momentum loss, the redistribution of mass from the lighter secondary to the heavier primary can expand the orbit. Over relatively short observational baselines, this mass transfer can temporarily mask secular decay, manifesting as a period increase. Secular or periodic changes in the $ETV$ diagrams of such binaries can reveal not only long-term orbital decay due to AML or temporary orbital growth due to mass transfer, but also cyclic angular momentum redistribution driven by the Applegate mechanism, wherein magnetic activity cycles modulate the star’s internal dynamics \citep{applegate1992}.

Periodic ETV changes have also been interpreted as the light-time effect (LiTE) caused by the presence of a third body. Notable examples include LX Ser, where a planetary-mass companion was proposed to explain periodic timing residuals \citep{li2017}, and DW UMa, which has been shown to display complex oscillations suggestive of a substellar or planetary-mass object \citep{Boyd2017}. Similar ETV behaviors have been observed in other SW Sex-type nova-like systems, such as TT Tri, NSVS 7178256 \citep{Boyd2023}, and SW Sex itself \citep{schafer2024}.

Furthermore, tertiaries within planetary mass limits have been suggested as the cause of periodic ETV variations in other CV subtypes, including dwarf novae (V2051 Oph: \citealt{qian2015}), magnetic (polar) CVs (HU Aqr: \citealt{qian2011}; DP Leo: \citealt{qian2010a}), CVs in hibernation (QS Vir: \citealt{qian2010b}), and pre-CVs (NN Ser: \citealt{beuermann2010}). The existence of such planets around cataclysmic variables raises profound questions regarding their formation and survival channels. These objects could be "first-generation" planets that survived the common envelope (CE) phase of the binary’s evolution, although this would require them to maintain stable orbits despite significant stellar mass loss. Alternatively, they may be "second-generation" planets formed post-CE from the metal-rich debris and wind-captured material ejected during the binary’s more violent evolutionary stages \citep{zorotovic2013,bear_soker2014}. Theoretical studies and simulations suggest that both formation channels are viable, and that planets can survive stellar evolution in a binary system up to the formation of a double degenerate system \citep{columba2023, ledda2023, nigioni2026}.

However, the LiTE models for explaining periodic ETV modulations has faced criticism. Points of contention include the presence of various alternative mechanisms causing orbital period variations in CVs \citep{bours2014,pulley2018,Boyd2023,pulley2025}, dynamical instabilities found in systems with multiple suggested planets \citep{wittenmyer2012, horner2013,mustill2013, Esmer2023TJAA....4S.102E}, and the tendency for the inferred parameters, such as the number and orbital periods of these planetary tertiaries, to change as more data accumulate over time. Recent ETV studies have therefore emphasized the need to compare LiTE interpretations with alternative mechanisms, such as magnetic-activity-driven period modulation, before attributing cyclic timing variations to a circumbinary companion \citep{basturk2026}.

Against this background, we focus on DW Ursae Majoris (DW UMa, PG 1030+590), a short-period cataclysmic variable (CV) belonging to the SW Sex subclass of nova-like systems. The first comprehensive photometric and spectroscopic analysis of DW UMa was conducted by \citet{Shafter1988}, who reported eclipses with depths of approximately 1.5 mag during the system's active state. A significant transition was observed in 1990, when \citet{Hessman1990} and \citet{Dhillon1994} reported the system entering a low state. During such quiescent phases, the luminosity of the accretion disk diminishes significantly, allowing the Balmer emission lines from the secondary star and the white dwarf itself to become detectable. These low states provide a rare and crucial opportunity for the direct analysis of the system's underlying stellar components.

With an orbital period of $0.136606$ days ($\approx 3.28$ h), it sits precisely in the critical evolutionary window, where magnetic braking is expected to cause AML, providing a sensitive probe into the dynamics of high-state accretion just before the gap transition. However, its orbital period had been suggested to increase by \citep{Boyd2023} contrary to the expectation from the AML, but in favor of the mass transfer from the secondary to the white dwarf companion. In the same study, \citep{Boyd2023} also find evidence of sinusoidal variations in the orbital periods superimposed on the increasing trend with different parameters from what they found in \citet{Boyd2017}. They attributed this cyclic behaviour they observed in the ETV diagram to either Applegate mechanism or a LiTE induced by a $10.06~M_{\rm jup}$ body on a 13.6-year orbit. \citet{demir2023} analyzed their ETV diagram based on a dataset that spans a longer observational baseline and found a more massive tertiary ($14.4~M_{\text jup}$ on an orbit with a longer orbital period of 15.2 years) from their LiTE model. 

In this study, we revisit the long-term eclipse-timing behaviour of DW UMa using 924 primary eclipse times spanning 41.27 yr, including new ground-based observations and TESS photometry. We systematically compare progressively nested timing models containing secular and periodic components, and assess the dynamical viability of the resulting multi-companion configurations through N-body integrations and local stability searches. We then examine magnetic-activity-driven mechanisms, including the Applegate, Lanza, and Azimuthal Dynamo Wave frameworks, as alternative explanations for the observed cyclic variations.

\section{Observations and Data Reduction}
\label{sec:data}

In order to conduct a robust and comprehensive investigation of the long-term orbital period variations of DW UMa, we needed new observations of the system to extend the baseline of observations with precise minima timings. Continuous time-series space photometry was secured from the Transiting Exoplanet Survey Satellite (TESS) archives to monitor rapid, uninterrupted eclipse profile behaviors over weeks-long baselines. Concurrently, ground-based multi-color photometric monitoring was carried out using meter-class facilities, complementing the dense space-based eclipse coverage that TESS provides for short-period evolved binaries \citep{esmer2024}. The ground-based observations were planned using \texttt{ObserPy}\footnote{https://github.com/baris-guler/ObserPy}, a Python-based observation-planning tool designed to identify the best nights of observations of a given target in terms of the length of a potential observation, the predicted timings of the minima during the night, and the altitude of the target at that time \citep{guler2025}.

\subsection{Photometric Observations}
\label{subsec:observations}
\subsubsection{T80 Observations}
\label{subsubsec:t80}

DW UMa was observed by making use of the 0.8\,m Prof. Dr. Berahitdin Albayrak telescope at the Ankara University Kreiken Observatory (AUKR) on four different nights in good weather conditions between 2023 March and 2024 October. The telescope features a Nasmyth focus design and is equipped with an Apogee Alta U9000 model CCD camera, which serves as the primary detector for high-precision time-series photometry. This configuration has a pixel resolution of $1024 \times 1024$, providing a $\sim13' \times 13'$ field of view (FoV), which facilitates differential aperture photometry by capturing multiple non-variable comparison stars within the same frame.  Observations were carried out using a standard Sloan Digital Sky Survey (SDSS) filter set. $2 \times 2$ binning has been used to optimize the signal-to-noise ratio (SNR). 

\subsubsection{TUG100 Observations}
\label{subsubsec:tug100}

The 1.0\,m Turkish telescope TUG100 at the Bak{\i}rl{\i}tepe / Antalya campus of the Turkish National Observatories (TRG\"oz) was used for a minimum light observation of DW UMa on 2025 March 21 in the SDSS-g$^{\prime}$ band. TUG100 is an $f/10$ Ritchey-Chrétien reflector equipped with a back-illuminated Spectral Instruments (SI) 1100 model cryogenic CCD camera mounted at its Cassegrain focus. The detector features a $4096 \times 4096$ pixel resolution chip, providing an expansive $21.5 \times 21.5$ arcminute-square FoV, which ensures the simultaneous capture of a sufficient number of non-variable comparison stars with similar colors and brightnesses to that of the target, enabling highly precise differential aperture photometry. Although the target is relatively bright, we made use of $2 \times 2$ binning mode to reduce the read-out time (to $\sim15$\,s), which is $\sim 45$ seconds in the unbinned mode decreasing sampling efficiency. 

\subsubsection{TESS Observations}
\label{subsubsec:tess}

TESS observed DW UMa in three sectors (21, 48, and 75) in its short cadence mode with 120 second-integration times, which provides an ideal compromise between high temporal resolution and sufficient signal-to-noise ratio to accurately track rapid structural changes in the light curves. The high-cadence timeseries data were retrieved from the Mikulski Archive for Space Telescopes (MAST) using the \texttt{lcm}\footnote{https://github.com/etvproject122f358/lcm} code developed by us to visualize, detrend, and normalize light curves from space and ground-based telescopes and to prepare them for further analysis. 

For the timing analysis, Simple Aperture Photometry (SAP) light curves prepared by the Science Processing Operations Center (SPOC) pipeline were utilized. The SAP fluxes were preferred as they preserve the long-term astrophysical trends and overall geometric integrity of the eclipses, which can sometimes be inadvertently affected by systemic co-trending basis vectors in Pre-search Data Conditioning (PDCSAP) products. The data points flagged with poor quality indicators (e.g., cosmic ray hits, thruster firings, or stray light anomalies) were systematically filtered out. The remaining continuous data segments were normalized by their median flux levels, and low-order polynomial functions were applied to remove any residual instrumental or spacecraft-related trends using \texttt{lcm}. The resulting clean, high-precision TESS light curves were subsequently used to derive precise mid-eclipse timings, minimizing systematic profile distortions and ensuring a homogeneous integration into the long-term timing analysis.

\subsection{Data Reduction and Timing Measurements}

The primary reduction of the raw CCD frames obtained from both the T80 and TUG100 telescopes was performed using the standard routines within the AstroImageJ (AIJ) software package \citep{collins2017}. The calibration workflow began with the construction of master calibration frames, where individual bias and dark frames were median-combined to minimize read-out and thermal noise, and multiple twilight sky-flat fields were combined and normalized to correct for pixel-to-pixel sensitivity variations. Each science frame was then sequentially corrected by subtracting the master bias/dark and dividing by the master flat-field frame. Following image calibration, high-precision differential aperture photometry was executed within AIJ too. A set of stable, non-variable comparison stars of similar brightness and color to the target was carefully selected within the FoV to establish a robust reference flux. The software dynamically tracked the stellar centroids to compensate for slight telescope guiding drifts, and the optimal apertures for the target, comparison, and sky background regions were determined based on the nightly seeing to maximize the signal-to-noise ratio. The resulting differential light curves were then extracted along with their associated photometric uncertainties, providing a clean time-series baseline free from airmass effects and instrumental variations, ready for precise mid-eclipse timing determinations.

To derive precise mid-eclipse timings for the system, we used the implementation of the classic \citet{kwee1956} technique (KvW) in the \texttt{Xtrema}\footnote{https://github.com/EnginBahar/Xtrema} software package \citep{bahar2015}. Because KvW algorithm computes the epoch of a minimum based on reflecting the light curve profile around a trial mid-eclipse axis, it exhibits a well-documented sensitivity to the reflection symmetry of the minima profiles. Crucially, DW UMa exhibits noticeable structural asymmetries in its eclipse profiles, likely driven by dynamic accretion features, persistent starspots, and/or gas stream occultations, which inherently pose challenges for this symmetric reflection approach and limit the absolute timing precision. Another drawback of the technique is introduced by its formal procedure to derive measurement uncertainties (given in the $\sigma_{\rm timing}$ column of the Table \ref{tab:minima_times}), which are underestimated. Nonetheless, since nearly all historical minima measurements available in the literature for this system have been derived via the KvW technique, its application was strictly necessary in our work to ensure a homogeneous and systematically consistent ETV data series, allowing for a reliable comparison across decades of long-term timing data. We provide the minima timings and their associated uncertainties we derived from the light curves in Figs.~\ref{fig:lc01}-\ref{fig:lc06} obtained with T80 and TUG100 and some observational details in Table \ref{tab:minima_times}.

\begin{table}
\centering
\caption{Primary eclipse minimum times of DW UMa measured from the new ground-based observations presented in this study. $\sigma_{\rm timing}$ denotes timing uncertainty. The label ``p'' indicates a primary eclipse.}
\label{tab:minima_times}
\setlength{\tabcolsep}{3.5pt}
\begin{tabular}{cccccc}
\hline
\hline
Minima Time & $\sigma_{\rm timing}$ & Type & Telescope & Exp.Time & Filter \\
(BJD$_{\rm TDB}$) & (s) & - & - & (s) & - \\
\hline
2459948.404355 & 12.91 & p & T80 & 100 & SDSS-$g^{\prime}$ \\
2459948.541125 & 9.98 & p & T80 & 100 & SDSS-$g^{\prime}$ \\
2459964.523090 & 3.38 & p & T80 & 200 & SDSS-$i^{\prime}$ \\
2459968.484754 & 8.85 & p & T80 & 120 & SDSS-$r^{\prime}$ \\
2459968.621562 & 7.95 & p & T80 & 120 & SDSS-$r^{\prime}$ \\
2460499.338457 & 4.72 & p & T80 & 65 & Clear \\
2460606.574647 & 1.48 & p & T80 & 60 & Clear \\
2460756.569096 & 2.59 & p & TUG100 & 50 & SDSS-$g^{\prime}$ \\
\hline
\end{tabular}
\end{table}

\section{Eclipse Timing Variations}
\label{sec:etv}
Post-common-envelope binary (PCEB) systems are particularly well suited to eclipse timing studies, as their short orbital periods, brief eclipse durations, and deep eclipse profiles enable mid-eclipse times to be measured with very high precision \citep{pribulla2012}. When eclipse timings are accumulated over many years, the resulting dataset becomes sensitive to circumbinary companions on long-period orbits that are often inaccessible to transit photometry or radial velocity surveys alone \citep{basturk2023, esmer2025}. Periodic timing signals must, however, be interpreted carefully, since a statistically acceptable fit does not necessarily correspond to a physically viable orbital structure. In this context, ETV analysis is valuable not only for identifying the mechanisms responsible for observed timing variations, such as magnetic activity, apsidal motion, or circumbinary companions, but also for testing whether formally acceptable LiTE solutions remain dynamically plausible over long timescales \citep{Esmer2023}.

\subsection{ETV Diagram of DW UMa}
\label{subsec:etv_diagram}

We combined our ground-based minima timings listed in Table \ref{tab:minima_times} with eclipse times measured from the TESS light curves in Sectors 21, 48, and 75 and with minima timings compiled from the published literature. In total, 924 times of minimum light, all converted to the $\mathrm{BJD}_{\mathrm{TDB}}$ standard, were used to construct the ETV diagram of DW UMa spanning an observational baseline of 41.27 yr. Secondary eclipses of DW UMa are considerably shallower than the primary eclipses and have poorly defined ingress and egress profiles; therefore, we excluded them from the timing analysis and constructed the ETV diagram using only primary minima. 

In high-inclination SW Sex stars, the primary eclipse reflects the occultation of the bright, extended accretion disc and its associated flow structures rather than the bare white dwarf. Localized asymmetries in the disc brightness distribution (e.g., bright spots or stream-overflow regions) can introduce epoch-dependent timing shifts on short timescales \citep{wood1989}, contributing to the intrinsic scatter typically observed in CV eclipse timings \citep{bruch1992, bruch2000}. However, such accretion-driven variations are predominantly stochastic \citep{bruch2014}.Generating multi-year periodicities via non-axisymmetric disc structures is also physically untenable, as the scale of azimuthally displaced emission needed to yield such timing residuals would severely distort the eclipse profiles and orbital humps beyond what is observed \citep{rubenstein1991, baptista1994, borges2008}. Furthermore, because secondary minima are faint, heavily obscured by flickering, and absent from historical archives, primary mid-eclipse timings remain the sole viable diagnostic for tracking multi-decade orbital period variations.

To calculate the predicted times of primary minima ($C$), we adopted the linear ephemeris of \cite{demir2023}. Using this ephemeris, we constructed the ETV diagram of DW UMa shown in Figure \ref{fig:model12_oc}. The complete timing dataset is provided as an online table.

\subsection{ETV Analysis}
\label{subsec:etv_analysis}

\begin{figure*}
    \centering
    \includegraphics[width=0.8\textwidth]{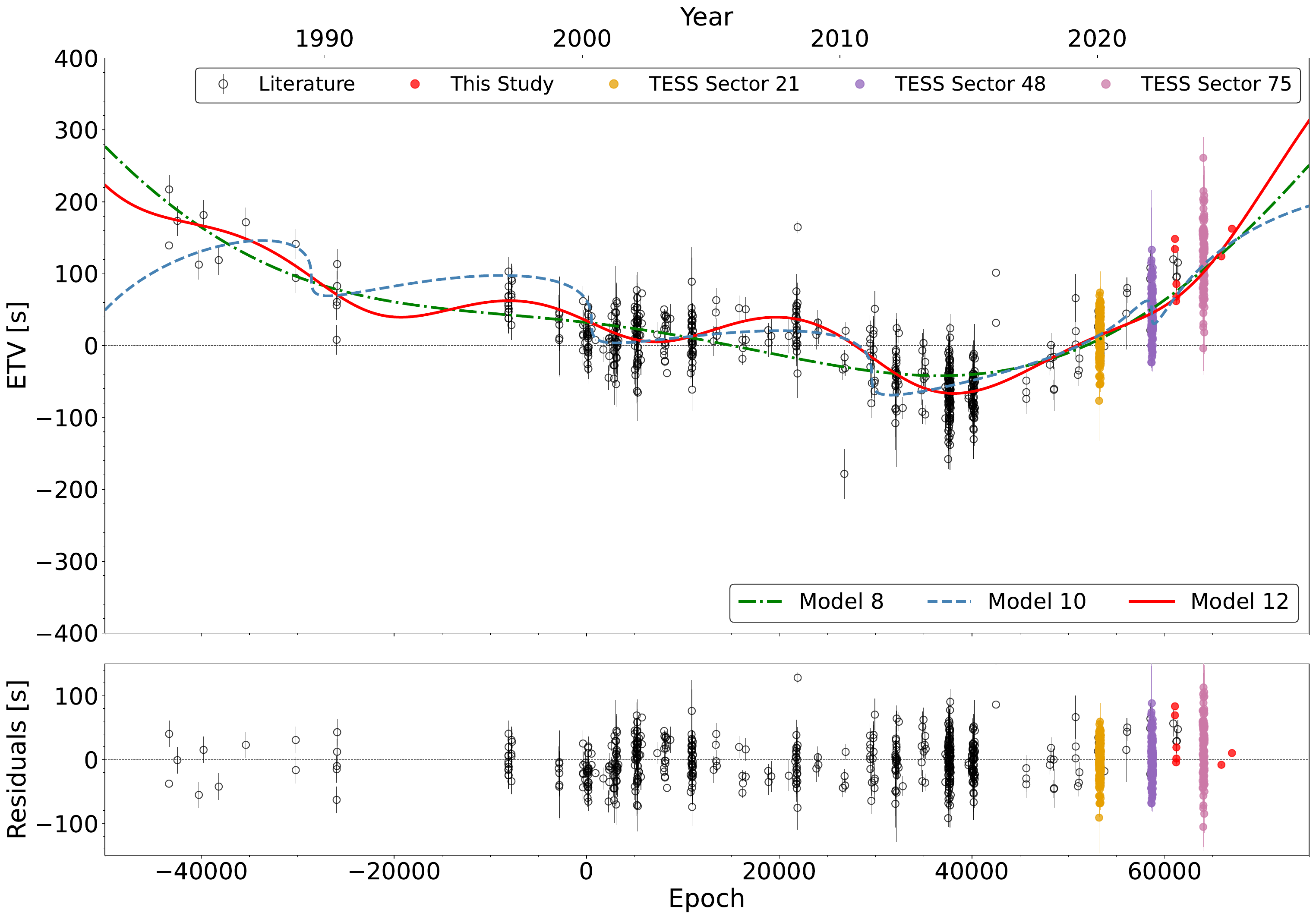}
\caption{
ETV diagram of DW~UMa constructed from the primary eclipse timings, with three model solutions overplotted. The literature timings are shown as open black circles, while the other timing measurements are shown with filled symbols: red circles for the ground-based timings obtained in this study, orange circles for TESS Sector~21, purple circles for TESS Sector~48, and pink circles for TESS Sector~75. The dash-dotted green, dashed blue, and solid red curves correspond to Models~8, 10, and 12, respectively. The lower panel shows the residuals with respect to Model~12.
}

    \label{fig:model12_oc}
\end{figure*}

To investigate the origin of the eclipse timing variations seen in Figure~\ref{fig:model12_oc}, we tested 14 models in a systematic hierarchy from the simplest to the most complex configurations, following an approach similar to those of \citet{Esmer2021,Esmer2023}. The model hierarchy began with a linear fit and was then extended to include a quadratic term and one, two, or three LiTE components. Given that the companion orbits may be either circular or eccentric, both fixed-circular ($e=0$) and free-eccentricity solutions were examined. This progressive approach allowed us to assess whether adding extra model components was statistically justified by the data, and whether the resulting orbital parameters remained physically meaningful. 

A linear correction term was included in all model configurations to account for the accumulation of uncertainties in the linear ephemeris elements ($T_0$ and $P_{\rm orb}$). 

The posterior distributions of the fitted parameters were explored using Markov Chain Monte Carlo sampling with the \texttt{emcee} package. In these calculations, 200 walkers were evolved for 10000 steps, and the first 5000 steps were discarded as burn-in to ensure stability. The reported parameter values correspond to the posterior medians, and the quoted uncertainties were derived from the corresponding posterior distributions.

For each model, the number of degrees of freedom was calculated as $\nu=N-k$, where $N=924$ is the total number of minimum-time measurements and $k$ is the number of free fitted parameters. The reduced chi-square was then obtained from $\chi^2_\nu=\chi^2/\nu$. To account for the different model complexities, we also computed the Akaike and Bayesian Information Criteria as ${\rm AIC}=\chi^2+2k$ and ${\rm BIC}=\chi^2+k\ln N$, respectively. The full set of model configurations is summarized in Table~\ref{tab:model_comparison}, where the models are listed in descending order of degrees of freedom (DoF).

The overall behavior of the ETV signal suggests that, in addition to the cyclic variations, a secular component may also be present. To test whether a quadratic component improves the description of the data, we fitted models both with and without a quadratic term. Although the inclusion of a quadratic term generally improved the physical interpretation of the ETV trend, the formally best statistical fit among all tested models was obtained with Model 10. This model corresponds to a \textit{Lin+2LiTE} solution with non-circular orbits. However, its inner companion converges to an extreme eccentricity of $e \simeq 0.99$, indicating a highly eccentric and physically implausible orbital configuration. This suggests that, in the absence of a quadratic term, the fit attempts to reproduce the long-term secular trend through the LiTE component by driving the orbital solution toward unrealistically high eccentricities. Therefore, the formally best statistical fit does not necessarily correspond to the most physically meaningful model.

The next best solution is Model 12, a Lin+Q+2LiTE model with free eccentricities. Although its $\chi^2$ is larger than that of Model 10, it yields a lower RMS of the timing residuals (34.14 s versus 36.19 s) and substantially more plausible orbital parameters. Model 12 therefore provides the more physically acceptable description of the ETV behaviour of DW UMa. Considering both the statistical behaviour and the physical plausibility of the fitted orbital parameters, Model 12 was adopted as the preferred interpretation of the system in terms of potential circumbinary companions. The posterior probability distributions of the parameters of Model 12 are shown in Figure \ref{fig:corner_plot_model12}.

Based on the linear component of this preferred fit (Model~12), we revised the linear ephemeris for the system as in Equation \ref{eq:linear_ephem}.

\begin{equation}
\mathrm{Min\,I}\,(\mathrm{BJD}_{\mathrm{TDB}})
=
2451605.976174(23)
+
0.1366065290(8)\,E
\label{eq:linear_ephem}
\end{equation}

The detailed fitted parameters of the two statistically preferred solutions, Models 10 and 12, are listed in Table~\ref{tab:lite_model_results} together with that of Model~8 which is a variant of Model~12 based on circular orbits ($e = 0$) to explain the periodic components, while their corresponding ETV fits are shown in Fig.~\ref{fig:model12_oc}.

\begin{table*}
\centering
\caption{Comparison of the tested ETV models, sorted in descending order of degrees of freedom (DoF). A linear term is included in all models; therefore, it is omitted from the model configuration names. $Q$ denotes the quadratic term, and LiTE represents the light-time effect of additional companion(s). The subscript ($e,\omega=0$) indicates that the corresponding LiTE component was fitted under the assumption of a circular orbit. The fit quality is evaluated using $\chi^2$, reduced $\chi^2_{\nu}$, AIC, BIC, and the RMS of the timing residuals. Boldface highlights Model 8, the circular $Q+2$LiTE reference solution; Model 10, which provides the formally best statistical fit; and Model 12, which is adopted as the physically motivated benchmark solution and yields the lowest RMS value.}
    \label{tab:model_comparison}
    \renewcommand{\arraystretch}{1.2}
    \begin{tabular}{c l c c c c c c}
        \hline\hline
        \textbf{Model Number} & \textbf{Model configuration} & $\chi^2$ & $\chi^2_{\nu}$ & \textbf{AIC} & \textbf{BIC} & \textbf{DoF} & \textbf{RMS (s)} \\
        \hline
         1  & Linear                  & 25960 & 28.157 & 25964 & 25974 & 922 & 64.61 \\
         2  & Q                       & 15679 & 17.025 & 15685 & 15700 & 921 & 47.87 \\
         3  & LiTE$_{e,\omega=0}$     & 13726 & 14.936 & 13736 & 13760 & 919 & 40.03 \\
         4  & Q+LiTE$_{e,\omega=0}$   & 12685 & 13.819 & 12697 & 12726 & 918 & 36.48 \\
         5  & LiTE                    & 13284 & 14.487 & 13298 & 13332 & 917 & 38.99 \\
         6  & Q+LiTE                  & 12720 & 13.887 & 12736 & 12774 & 916 & 44.05 \\
         7  & 2LiTE$_{e,\omega=0}$    & 14428 & 15.751 & 14444 & 14482 & 916 & 43.07 \\
         \textbf{8}  & \textbf{Q+2LiTE$_{e,\omega=0}$}  & \textbf{12686} & \textbf{13.865} & \textbf{12704} & \textbf{12747} & \textbf{915} & \textbf{36.54} \\
         9  & 3LiTE$_{e,\omega=0}$    & 12224 & 13.389 & 12246 & 12299 & 913 & 35.67 \\
        \textbf{10} & \textbf{2LiTE}   & \textbf{10971} & \textbf{12.030} & \textbf{10995} & \textbf{11053} & \textbf{912} & \textbf{36.19} \\
         11 & Q+3LiTE$_{e,\omega=0}$  & 12270 & 13.455 & 12294 & 12352 & 912 & 35.95 \\
        \textbf{12} & \textbf{Q+2LiTE} & \textbf{11708} & \textbf{12.852} & \textbf{11734} & \textbf{11797} & \textbf{911} & \textbf{34.14} \\
         13 & 3LiTE                   & 12242 & 13.498 & 12276 & 12358 & 907 & 36.65 \\
         14 & Q+3LiTE                 & 12235 & 13.505 & 12271 & 12357 & 906 & 35.70 \\
        \hline\hline
    \end{tabular}
\end{table*}

\begin{table*}
  \centering
  \small
  \renewcommand{\arraystretch}{1.2}
  \caption{Posterior median values and uncertainties for the fitted parameters of Model~8, Model~10, and Model~12. System parameters and LiTE companion parameters are given for the inner ($b$) and outer ($c$) components.}
  \label{tab:lite_model_results}
  \resizebox{\textwidth}{!}{%
  \begin{tabular}{lcccccc}
    \hline
    & \multicolumn{2}{c}{\textbf{Model 8}} 
    & \multicolumn{2}{c}{\textbf{Model 10}} 
    & \multicolumn{2}{c}{\textbf{Model 12}} \\
    \hline\hline
    \textbf{Parameter (Unit)}
    & \textbf{Inner Body ($b$)} 
    & \textbf{Outer Body ($c$)}
    & \textbf{Inner Body ($b$)} 
    & \textbf{Outer Body ($c$)}
    & \textbf{Inner Body ($b$)} 
    & \textbf{Outer Body ($c$)} \\
    \hline
    \hline

    $T_0$ (BJD) 
    & \multicolumn{2}{c}{$2451605.976381(13)$} 
    & \multicolumn{2}{c}{$2451605.977091(18)$} 
    & \multicolumn{2}{c}{$2451605.976174(23)$} \\

    $P$ (day) 
    & \multicolumn{2}{c}{$0.1366065276(10)$} 
    & \multicolumn{2}{c}{$0.1366065674(4)$} 
    & \multicolumn{2}{c}{$0.1366065290(8)$} \\

    $Q$ (day\,cycle$^{-2}$) 
    & \multicolumn{2}{c}{$1.059(0.019)\times10^{-12}$} 
    & \multicolumn{2}{c}{$-$} 
    & \multicolumn{2}{c}{$1.16(0.022)\times10^{-12}$} \\

    $P_{\rm LiTE}$ (yr) 
    & $36.80 \pm 0.30$ 
    & $39.21 \pm 0.56$ 
    & $10.878 \pm 0.001$ 
    & $42.37 \pm 0.31$ 
    & $10.54 \pm 0.05$ 
    & $38.53 \pm 0.33$ \\

    $A_{\rm LiTE}$ (s) 
    & $62.70 \pm 1.29$ 
    & $4.61 \pm 0.84$ 
    & $35.77 \pm 0.83$ 
    & $102.04 \pm 1.20$ 
    & $23.50 \pm 0.67$ 
    & $93.77 \pm 2.04$ \\

    $e$ 
    & $0$ 
    & $0$ 
    & $0.9900 \pm 0.0001$ 
    & $0.723 \pm 0.012$ 
    & $0.09 \pm 0.03$ 
    & $0.40 \pm 0.02$ \\

    $\omega$ ($^\circ$) 
    & $0$ 
    & $0$ 
    & $183.1 \pm 0.2$ 
    & $356.3 \pm 1.0$ 
    & $240.5 \pm 6.2$ 
    & $205.3 \pm 3.6$ \\

    $a_{\rm bin}\sin i$ (AU) 
    & $0.126 \pm 0.003$ 
    & $0.0092 \pm 0.0017$ 
    & $0.474 \pm 0.012$ 
    & $0.295 \pm 0.006$ 
    & $0.047 \pm 0.001$ 
    & $0.201 \pm 0.005$ \\

    $f(m)$ ($M_{\text{Jup}}$) 
    & $1.47(0.09)\times10^{-6}$ 
    & $5.14(2.80)\times10^{-10}$ 
    & $9.42(0.69)\times10^{-1}$ 
    & $1.50(0.10)\times10^{-2}$ 
    & $9.88(0.85)\times10^{-4}$ 
    & $5.76(0.42)\times10^{-3}$ \\

    $m\sin i$ ($M_{\rm Jup}$) 
    & $12.54 \pm 0.99$ 
    & $0.878 \pm 0.173$ 
    & $112.7 \pm 8.8$ 
    & $27.05 \pm 2.13$ 
    & $10.82 \pm 0.88$ 
    & $19.57 \pm 1.55$ \\

    $a\sin i$ (AU) 
    & $11.34 \pm 0.45$ 
    & $11.91 \pm 0.48$ 
    & $4.76 \pm 0.20$ 
    & $12.36 \pm 0.50$ 
    & $4.93 \pm 0.20$ 
    & $11.65 \pm 0.47$ \\

    $T_{0,{\rm LiTE}}$ (BJD) 
    & $2462330.2 \pm 81.1$ 
    & $2449399.6 \pm 271.8$ 
    & $2451676.00 \pm 0.05$ 
    & $2475087.4 \pm 110.3$ 
    & $2452256.9 \pm 65.0$ 
    & $2470913.8 \pm 139.8$ \\

    \hline\hline
  \end{tabular}%
  }
\end{table*}

The positive quadratic term in Model~12 ($Q$ in Table~\ref{tab:lite_model_results}) indicates a secular trend in the ETV diagram, which can be interpreted as orbital growth in the window of observations. In an SW~Sex system, such as DW UMa, the cooler component is expected to fill its Roche lobe and transfer mass to the accretion disk around the white dwarf primary, which should cause the orbit to grow since the mass ratio of the binary ($q = M_2 / M_1$) will decrease and the distance of the secondary to the common center of mass will be larger with the conservation of mass and angular momentum assumptions. The mass transfer rate ($\Delta M$) based on the quadratic term can be determined via Equation~\ref{eq:masstransfer}, based on the quadratic term (Q), which gives the rate of period change due to the secular trend ($dP / dE = 2Q$).

\begin{equation}
\frac{\dot{P}}{P} =
3 \frac{\dot{J}}{J}
- 3 \dot{M}_2
\left( \frac{M_1 - M_2}{M_1 M_2} \right)
\label{eq:masstransfer}
\end{equation}

where $\dot{P}/P$ is the fractional rate of change of the orbital period, $M_1$ and $M_2$ are the masses of the white dwarf primary and the donor secondary, respectively, and $\dot{M}_2 < 0$ is the secular mass-loss rate of the donor. The term $\dot{J}/J$ represents the fractional rate of change of orbital angular momentum; in the idealized case of conservative mass transfer, $\dot{J} = 0$. In cataclysmic variables, however, non-conservative angular momentum loss (AML) via magnetic braking and gravitational radiation ensures that $\dot{J} < 0$. This continuous drain of angular momentum drives the secular shrinkage of the binary orbit and the corresponding decrease in orbital period over evolutionary timescales. This is the fundamental driver of CV evolution; it keeps the secondary star in contact with its Roche lobe over millions of years. The entire second term, on the other hand, is positive because $\dot{M}_2$ is negative since, in the mass transfer, the donor is the secondary star. This term tries to expand the orbit and increase the orbital period and can dominate on shorter timescales. Assuming conservative mass transfer ($\dot{J}/J = 0$) where mass lost by the secondary is fully accreted by the white dwarf, the observed period increase ($\dot{P}/P > 0$) derived from the quadratic term ($Q$) in Model~12 (Table~\ref{tab:lite_model_results}) yields a mass transfer rate of $\dot{M} = (7.44 \pm 4.09) \times 10^{-9}\,M_{\odot}\text{ yr}^{-1}$ using the stellar masses from \citet{Araujo-Betancor2003}.

The relatively large reduced $\chi^2$ values indicate that the scatter in the ETV data is larger than expected from the formal timing uncertainties alone. This is likely due to additional timing jitter caused by asymmetric and variable eclipse profiles, together with the known tendency of the KvW method to underestimate uncertainties for non-symmetric minima. We therefore use the $\chi^2$-based criteria primarily as relative model-comparison diagnostics.

\section{Dynamical Stability Analysis}

To assess the physical viability of the multi-body solutions inferred from the ETV analysis, we performed a comprehensive dynamical-stability investigation following approaches previously applied by \citet{Esmer2021,Esmer2022,Esmer2023}. This analysis consists of two complementary approaches: (i) direct N-body integrations of the best-fit configurations, and (ii) exploration of the local parameter space to identify any nearby stable solutions.

We carried out N-body simulations for all models containing more than one additional body (Models 7 - 14). In each case, the simulations were initialized using the posterior median parameters derived from the ETV models. We assumed edge-on configurations ($i = 90^\circ$), such that the minimum masses correspond to the true masses ($m = m \sin i$), and adopted coplanar orbits for all bodies.

The central binary was approximated as a single object with the total mass of the system, and all additional companions were treated as point masses orbiting this central object. The integrations were performed using the \texttt{REBOUND} N-body package \citep{Rebound2012A&A...537A.128R} with the high-accuracy \texttt{IAS15} integrator \citep{IAS152015MNRAS.446.1424R}. Each system was evolved over a range of timescales sufficient to evaluate both short-term dynamical behavior and long-term stability.

In all cases, the systems exhibited strongly chaotic evolution, typically followed by the ejection of one of the companions. The ejection timescales span approximately $10^{5}$ to $10^{7}$ days, while chaotic behavior is already evident at much earlier times. These results demonstrate that none of the best-fit multi-body configurations correspond to dynamically stable systems.

Given the instability of the nominal solutions, we investigated whether small perturbations in parameter space could yield dynamically stable configurations. For each model, we performed two-dimensional grid searches targeting the parameters most likely to influence stability, focusing on the outermost companion.

For models with free eccentricity, we explored grids in eccentricity versus semi-major axis. For models with circular orbit assumptions, we instead explored semi-major axis versus mass. The scanned ranges were constructed such that the inner boundary of the semi-major axis grid lies just beyond the orbit of the adjacent inner companion. An initial coarse grid was used to identify candidate stable regions, followed by higher-resolution scans where stability was detected.

All integrations in this phase were performed using \texttt{REBOUND} with the symplectic \texttt{SABA} integrator \citep{SABA} with the fourth-order corrector (CM4). The timestep was set to be no larger than $1/50$ of the orbital period of the innermost additional body, and each system was evolved for at least $5000$ orbital periods of the outermost companion. We performed a frequency map analysis \citep{Laskar1990Icar...88..266L, Laskar1993PhyD...67..257L}, and used \texttt{TRIP} code \citep{TRIP10.1145/1940475.1940518} for the calculation of the frequencies that correspond to the mean motion of the bodies (detailed explanation in \citealt{Esmer2021}). As in the previous analysis, we assumed coplanar, edge-on configurations and treated the binary as a single central mass.

\begin{figure}
    \centering
    \includegraphics[width=0.98\columnwidth]{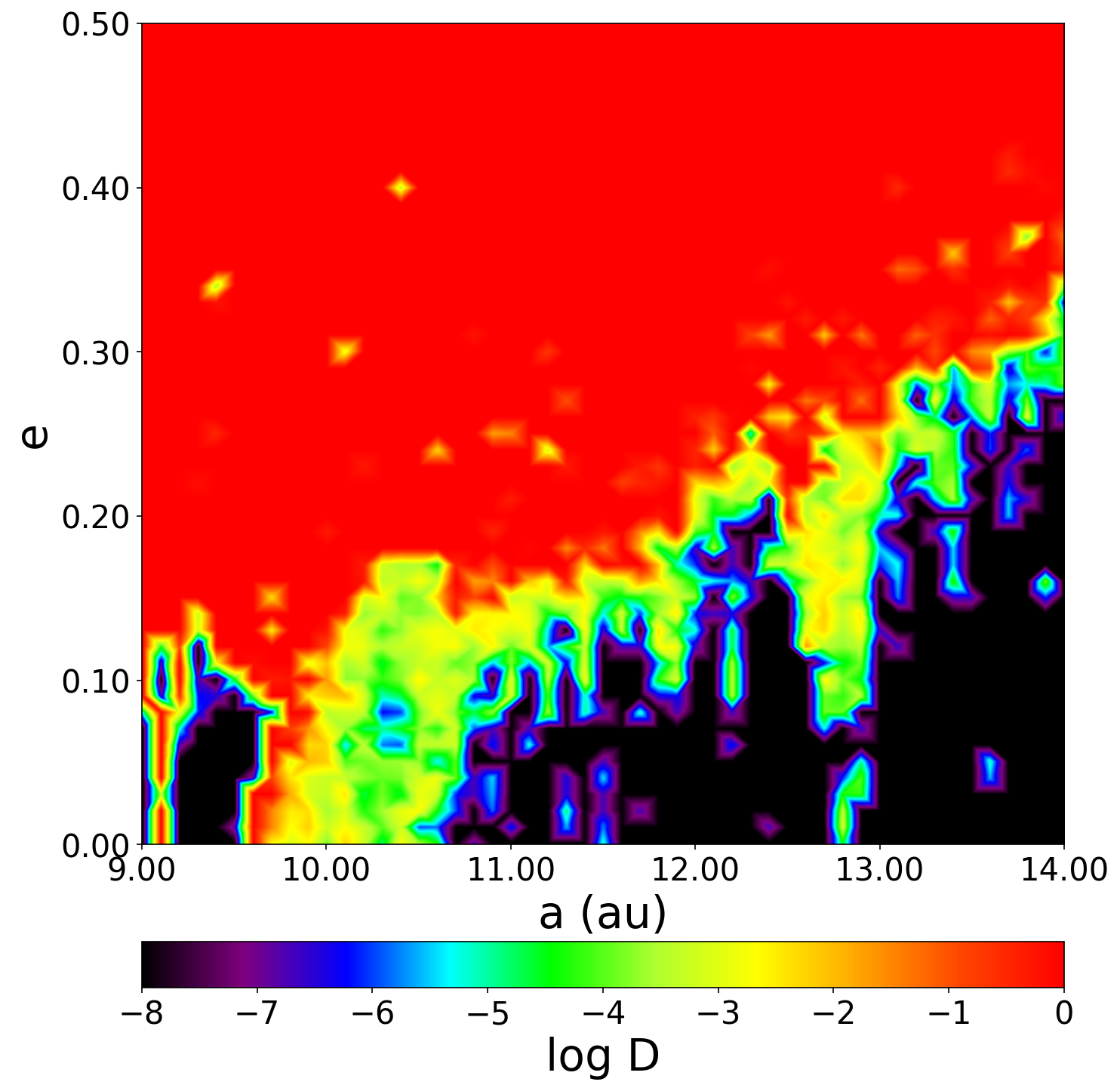}
    \caption{Stability map for Model 12 showing the dynamical behavior as a function of the semi-major axis ($a$) and eccentricity ($e$) of the outer companion. The color scale represents the logarithm of the instability metric ($\log D$), where lower values (dark colors) indicate stable configurations and higher values (warm colors) indicate chaotic or unstable behavior. The posterior best-fit solution ($a = 11.65 \pm 0.47$ AU, $e = 0.40 \pm 0.02$) lies in a highly unstable region. Stable configurations are confined to significantly lower eccentricities ($e \lesssim 0.12$), demonstrating that the ETV-derived parameters do not correspond to a dynamically viable configuration.}
    \label{fig:m12_fma}
\end{figure}

The results of these searches indicate that Models 8, 10, 11, 13, and 14 exhibit fully chaotic behavior across the explored parameter space, with none of the tested configurations surviving without close encounters or ejections. Models 7, 9, and 12 show limited regions of stability; however, these regions are not located near the best-fit solutions. For Model 7, the nearest stable configuration is offset by approximately $6\sigma$ in semi-major axis and $11\sigma$ in mass. For Model 9, the closest stable region lies $\sim 5\sigma$ away in semi-major axis and $\sim 3\sigma$ in mass. For Model 12, stability is achievable over a range of semi-major axis values, but only for significantly lower eccentricities. In particular, the eccentricity must be reduced to $e \approx 0.12$, compared to the best-fit value of $e \approx 0.4$, corresponding to a deviation of approximately $12\sigma$. Although Model 12 provides one of the statistically preferred fits and exhibits limited stable regions, these regions are far from the best-fit solution, underscoring the dynamical inconsistency of the model. The corresponding stability map is shown in Fig.~\ref{fig:m12_fma}. A concise summary of both the direct integrations and the stability searches is given in Table~\ref{tab:dynamics}. We provide the results also for Model 8 in Table~\ref{tab:dynamics} because it is similar to Model 12 in its components (\textit{Q+2LiTE}) but based on circular orbit assumptions for the two additional bodies leading to LiTE.

\begin{table*}
\centering
\caption{Summary of dynamical stability analysis. Column (i) shows the results of direct N-body integrations of the best-fit solutions. Column (ii) summarizes the outcomes of local stability searches. Here, $a$, $m$, and $e$ denote the semi-major axis, mass, and eccentricity of the outermost companion, respectively. The symbol $\Delta$ indicates the deviation from the best-fit value in units of the posterior uncertainty ($\sigma$), i.e., the distance in parameter space required to reach a stable configuration.}\label{tab:dynamics}
\begin{tabular}{c c c c}
\hline
Model & Configuration & 
(i) N-body Result & 
(ii) Stability Search \\
\hline

7  & 2LiTE$_{\mathrm{circ}}$ 
   & Unstable ($\sim10^{7}$ d) 
   & Stable region at $\Delta a \sim 6\sigma$, $\Delta m \sim 11\sigma$ \\

8  & Q+2LiTE$_{\mathrm{circ}}$ 
   & Unstable ($\sim10^{6}$ d) 
   & No stable configurations\\

9  & 3LiTE$_{\mathrm{circ}}$ 
   & Unstable ($\sim10^{7}$ d) 
   & Stable at $\Delta a \sim 5\sigma$, $\Delta m \sim 3\sigma$\\

10 & 2LiTE 
   & Unstable ($\sim10^{5}$ d) 
   & No stable configurations\\

11 & Q+3LiTE$_{\mathrm{circ}}$ 
   & Unstable ($\sim10^{7}$ d) 
   & No stable configurations\\

12 & Q+2LiTE 
   & Unstable ($\sim10^{7}$ d) 
   & Stable only if $e \lesssim 0.12$ ($\sim12\sigma$ away)\\

13 & 3LiTE 
   & Unstable ($\sim10^{6}$ d) 
   & No stable configurations\\

14 & Q+3LiTE 
   & Unstable ($\sim10^{6}$ d) 
   & No stable configurations\\

\hline
\end{tabular}
\end{table*}

For models involving three additional bodies (Models 9, 11, 13, and 14), we also performed targeted scans of the intermediate companion parameters to test whether these bodies drive the instability. These additional searches did not reveal any stable configurations, and in most cases the integrations terminated early due to ejections or close encounters.

The combined results of the direct N-body integrations and the parameter space exploration (Table~\ref{tab:dynamics}) demonstrate that none of the proposed multi-body configurations, nor their immediate parameter neighborhoods, correspond to dynamically stable systems. Even in cases where stability is formally achievable, it requires parameter values that are significantly inconsistent with the ETV-derived solutions. These findings strongly suggest that the LiTE-based multi-companion interpretations are unlikely to represent the true physical origin of the observed ETV signal in DW UMa, and alternative mechanisms may provide a more plausible explanation for the observed timing variations.

\section{Magnetic Activity}
\label{sec:magnetic_activity}

\begin{table}
\centering
\caption{Adopted system and donor-star parameters used in the magnetic-activity calculations. The stellar and orbital parameters are adopted from \citep{Araujo-Betancor2003}, while the temperature and luminosity limits correspond to the M3.5--M7 spectral-type range from \citet{Pecaut2013}.}
\label{tab:magnetic_activity_parameters}
\begin{tabular}{lc}
\hline
Parameter & Adopted value \\
\hline
$M_1$ & $0.77 \pm 0.07 \,M_{\odot}$ \\
$M_2$ & $0.30 \pm 0.10 \,M_{\odot}$ \\
$R_1$ & $0.012 \pm 0.001\,R_{\odot}$ \\
$R_2$ & $0.34 \pm 0.04\,R_{\odot}$ \\
$a_{\rm bin}$ & $1.14 \pm 0.06\,R_{\odot}$ \\
$P_{\rm bin}$ & $0.1366065290(8)\,{\rm d}$ \\
\hline
M3.5~V  & $T_{\rm eff}=3270~{\rm K}$,\quad $\log(L_2/L_{\odot})=-2.03$ \\
M7~V  & $T_{\rm eff}=2680~{\rm K}$,\quad $\log(L_2/L_{\odot})=-3.19$ \\
\hline
\end{tabular}
\end{table}

With circumbinary multi-body configurations ruled out on dynamical grounds, we next investigate magnetic activity in the M-dwarf donor star as an alternative origin for the cyclic timing variations in DW~UMa. In what follows, we establish the adopted physical parameters of the secondary and evaluate the energetic viability of internal magnetic-activity mechanisms.

Crucially, ruling out the planetary interpretation does not invalidate the underlying empirical periodicities detected in the timing data. We therefore evaluate whether intrinsic stellar mechanisms can independently drive period modulations on these exact timescales ($P_{\mathrm{cyc}} = P_{\mathrm{mod}}$), without assuming any multi-companion configuration. While classic Applegate-type formulations typically consider a single monolithic cycle, modern dynamo theories, such as Azimuthal Dynamo Waves (ADW), demonstrate that non-linear dynamo modes in rapidly rotating convective envelopes naturally produce multi-periodic modulations with variable cycles and amplitudes \citep{navarrete2026}, mimicking superimposed periodic components. Consequently, we test the energetic feasibility of the donor star independently generating the required quadrupole moment variations ($\Delta Q$) at each observed frequency via the \citet{applegate1992} mechanism.

\begin{table*}
  
\caption{
 Energy budget of the Applegate mechanism evaluated for the two empirical cyclic modulations of DW UMa from Model 8 ($Q + 2$-component cyclic fit; this study). Stellar parameters are adopted from \citet{Araujo-Betancor2003} and listed in Table~\ref{tab:magnetic_activity_parameters}, where the effective temperatures and luminosities taken from \citet{Pecaut2013} correspond to the M3.5\,V and M7\,V spectral-type brackets.
 The modulation periods ($P_{\mathrm{mod}}$) and ETV semi-amplitudes ($A_{\mathrm{ETV}}$) are taken from the linear-corrected Model 8 solution of this work).
 $\Delta E / E_\mathrm{sec}$ is the ratio of the energy required by the mechanism to the total energy radiated by the secondary over one modulation cycle; values $\ll 1$ indicate energetic feasibility given for thin-shell, constant density, and two-zone models of \citet{Volschow2016} in respected columns. $\mathcal{A}$ is the Applegate-parameter.}
  \label{tab:applegate_dwuma}
  \setlength{\tabcolsep}{6pt}
  \begin{tabular}{llcccccc}
    \hline\hline
    Modulation & $T_2$ (K) & $P_\mathrm{mod}$ (yr) & $A_\mathrm{ETV}$ (s)
              & $\mathcal{A}$
              & $\Delta E/E_\mathrm{sec}$\,(thin-shell)
              & $\Delta E/E_\mathrm{sec}$\,(const.-density)
              & $\Delta E/E_\mathrm{sec}$\,(two-zone) \\
    \hline
    \multicolumn{8}{c}{\textit{M3.5\,V secondary} ($T_2 = 3270$\,K,
      $\log L_2/L_\odot = -2.03$)} \\
    \hline
    Cycle 1  & 3270 & 36.8 & 62.7 & 0.011 & 0.010  & 64.668  & 0.231 \\
    Cycle 2 & 3270 & 39.2 &  4.61& 0.001 & $<$0.001 & 4.190 & 0.001 \\
    \hline
    \multicolumn{8}{c}{\textit{M7\,V secondary} ($T_2 = 2680$\,K,
      $\log L_2/L_\odot = -3.19$)} \\
    \hline
    Cycle 1  & 2680 & 36.8 & 62.7 & 0.011 & 0.023  & 934.729 & 3.335 \\
    Cycle 2 & 2680 & 39.2 &  4.60& 0.001 & $<$0.001 & 60.437& 0.015 \\
    \hline
  \end{tabular}
  \end{table*}

The donor stars of SW~Sex-type nova-like cataclysmic variables are expected to be late-type, convective stars.
Therefore, magnetic activity in the secondary star may, in principle, produce quasi-periodic orbital-period variations, either through changes
in the stellar gravitational quadrupole moment as described by the Applegate mechanism \citep{applegate1992}, through magnetic spin-orbit coupling as proposed by \citet{lanza2020}, or by the Azimuthal Dynamo Waves (ADW) enhancing the quadrupole moment changes and creating density perturbations as suggested by \citet{navarrete2026}.

In order to assess the potential of these mechanisms to lead to the observed ETVs, we needed system and companion parameters of DW UMa. There is no direct spectroscopic determination of the effective temperature of the secondary star in DW~UMa. However, \citet{Araujo-Betancor2003}
estimated the spectral type of the donor to lie between approximately M3.5 and M7, depending on the adopted distance and the flux contribution
of the secondary. In this work, the stellar and orbital parameters of the binary were adopted from the literature values compiled in the CuPS-ETV \footnote{https://cups.astrotux.org/} catalogue, which is based on the system parameters reported by \citet{Araujo-Betancor2003} for DW UMa and related ETV-oriented compilations 
\citep{sertkan2025}. The adopted system parameters based on Hubble Space Telescope (HST) observations of the system and the mass-period relation for secondaries in CVs  \citep{smith_dhillon1998} are listed in Table~\ref{tab:magnetic_activity_parameters} as well as luminosities and temperatures for the cool secondary obtained from the tables of \citet{Pecaut2013} for two different spectral-types given by \citet{Araujo-Betancor2003}. 

We did not compute the luminosity of the secondary star in Table~\ref{tab:magnetic_activity_parameters} from a blackbody approximation. Instead, we adopted the effective temperatures and tabulated luminosities corresponding to the M3.5 and M7 spectral types from the calibration of \citet{Pecaut2013}. These values were used as representative limiting cases for the magnetic-activity calculations. Accordingly, we considered an M3.5~V secondary with $T_{\rm eff}=3270~{\rm K}$ and $\log(L_2/L_{\odot})=-2.03$, and an M7~V secondary with $T_{\rm eff}=2680~{\rm K}$ and $\log(L_2/L_{\odot})=-3.19$. We note that these values should be regarded as approximate reference estimates, since the donor in a cataclysmic variable may differ from an isolated main-sequence star.

The magnetic-activity calculations were carried out for two representative ETV solutions using the Python code \texttt{mamc}\footnote{https://github.com/etvproject122f358/mamc} that we developed for this purpose based on the formalisms of each mechanism. First, we used Model~8, which corresponds to the
$Q+2{\rm LiTE}$ solution with circular LiTE components. Although Model~8 is not the statistically preferred ETV solution, it provides a useful reference case for testing magnetic activity because the cyclic timing signals are represented without invoking eccentric companion orbits. This is more appropriate for a magnetic-activity interpretation, where the observed modulation is treated as an orbital-period variation rather than as the Keplerian motion of eccentric circumbinary companions.

For comparison, we also repeated the magnetic activity calculations using the ETV parameters of Model~12. Model~12 is the physically preferred ETV solution among the statistically competitive models, as it provides a more plausible orbital configuration than the formally best-fitting eccentric solution and yields the lowest RMS of the timing residuals. Including both Model~8 and Model~12, therefore, allows us to examine whether the energetic requirements of magnetic activity depend strongly on the adopted ETV parametrization.

\subsection{Applegate Mechanism}
The energetic feasibility of the Applegate mechanism was evaluated based on the analytical approximations of \citet{Volschow2016} using \texttt{mamc}. For each ETV component, we calculated the required energy relative to the total radiative energy of the secondary over one modulation cycle, $\Delta E/E_{\rm sec}$, using the thin-shell, constant-density, and two-zone approximations. Values of $\Delta E/E_{\rm sec}<1$ indicate that the required energy can, in principle, be supplied by the secondary star within the corresponding modulation period, whereas values significantly larger than unity indicate an energetically unfavourable configuration.

For Model~8, the Applegate energy budget is summarized in Table~\ref{tab:applegate_dwuma}. The two cyclic components have modulation periods of $P_{\rm mod}=36.80$ yr and $39.20$ yr. In this case, the thin-shell approximation generally yields energetically favourable solutions for both temperature limits for the cooler donor star. The two-zone approximation also remains favourable for the lower-amplitude component, while the larger-amplitude component becomes more restrictive, especially for the cooler M7~V secondary. In contrast, the constant-density approximation requires substantially larger energies and does not provide a favourable interpretation for either signal. These results indicate that, within the Applegate framework, the lower-amplitude modulation is the more plausible candidate for a magnetic origin.

The Applegate calculation for Model~12 is presented in Table~\ref{tab:applegate_dwuma_m12}. This test is important because Model~12 represents the preferred ETV description of DW~UMa among the physically plausible timing solutions. The results based on Model~12 parameters show that the constant-density approximation is energetically unfavourable. The thin-shell approximation remains below unity for both periodic components and both donor-temperature limits, whereas the two-zone approximation is more sensitive to the adopted donor luminosity and to the amplitude of the ETV signal. This behaviour demonstrates that the energetic viability of magnetic activity is model-dependent and depends on both the ETV amplitude and the assumed donor-star properties.


\begin{table*}
  \centering
  \caption{
  Energy budget of the Applegate mechanism evaluated for the two cyclic modulation components of DW UMa from Model 12
  }
  \label{tab:applegate_dwuma_m12}
  \setlength{\tabcolsep}{6pt}
  \begin{tabular}{llcccccc}
    \hline\hline
    Modulation & $T_2$ (K) & $P_\mathrm{mod}$ (yr) & $A_\mathrm{ETV}$ (s)
              & $\mathcal{A}$
              & $\Delta E/E_\mathrm{sec}$\,(thin-shell)
              & $\Delta E/E_\mathrm{sec}$\,(const.-density)
              & $\Delta E/E_\mathrm{sec}$\,(two-zone) \\
    \hline
    \multicolumn{8}{c}{\textit{M3.5\,V secondary} ($T_2 = 3270$\,K,
      $\log L_2/L_\odot = -2.03$)} \\
    \hline
    Cycle 1  & 3270 & 10.54 & 23.50 & 0.014 & 0.061  & 295.461 & 1.382 \\
    Cycle 2 & 3270 & 38.53 & 93.77 & 0.016 & 0.020  &  88.223 & 0.451 \\
    \hline
    \multicolumn{8}{c}{\textit{M7\,V secondary} ($T_2 = 2680$\,K,
      $\log L_2/L_\odot = -3.19$)} \\
    \hline
    Cycle 1  & 2680 & 10.54 & 23.50 & 0.014 & 0.135  & 4270.715 & 19.975 \\
    Cycle 2 & 2680 & 38.53 & 93.77 & 0.016 & 0.044  & 1275.205 &  6.515 \\
    \hline
  \end{tabular}
\end{table*}

\subsection{Lanza Mechanism}

The results of the Lanza spin--orbit coupling test \citet{lanza2020} applied by employing \texttt{mamc} indicates that the feasibility of this mechanism is strongly dependent on the adopted donor luminosity and on the ratio $A_{\rm ETV}/P_{\rm mod}$. For the M3.5-donor case, only the lower-amplitude outer signal of Model~8 yields
$(\Delta T/L)/P_{\rm mod}<1$, suggesting that this component may be energetically compatible with the Lanza scenario. In contrast, the shorter period signal of Model~8 and both periodic components of Model~12 require energy-supply timescales longer than their corresponding modulation periods. For the cooler M7 donor case, all values of $(\Delta T/L)/P_{\rm mod}$ are significantly larger than unity, making the Lanza mechanism energetically unfavourable under this assumption.


\begin{table*}
\centering
\setlength{\tabcolsep}{30pt}
\renewcommand{\arraystretch}{}
\caption{Results of the Lanza spin--orbit coupling model for DW~UMa. The calculations were performed by using \texttt{mamc} for the two cyclic components of Model~8 and Model~12, using the M3.5~V and M7~V donor-star luminosity limits. 
$\Delta T/L$ is the energy-supply timescale, $P_{\rm mod}$ is the observed modulation period, and $(\Delta T/L)/P_{\rm mod}$ is used as the energetic feasibility criterion.}
\label{tab:lanza_results}
\resizebox{\textwidth}{!}{%
\begin{tabular}{llccc}
\hline
Model &
Modulation &
$\Delta T/L$ (yr) &
$P_{\rm mod}$ (yr) &
$(\Delta T/L)/P_{\rm mod}$ \\
\hline

\multicolumn{5}{c}{\textit{M3.5\,V secondary} ($T_2 = 3270$\,K,
      $\log L_2/L_\odot = -2.03$)} \\
\hline
Model~8  & Cycle 1 & 153.50 & 36.80 & 4.17  \\
Model~8  & Cycle 2 & 10.57  & 39.20 & 0.27  \\
Model~12 & Cycle 1 & 115.40 & 10.54 & 10.95 \\
Model~12 & Cycle 2 & 219.26 & 38.53 & 5.69  \\
\hline

\multicolumn{5}{c}{\textit{M7\,V secondary} ($T_2 = 2680$\,K,
      $\log L_2/L_\odot = -3.19$)} \\
\hline
Model~8  & Cycle 1 & 2218.80 & 36.80 & 60.29  \\
Model~8  & Cycle 2 & 152.82  & 39.20 & 3.90   \\
Model~12 & Cycle 1 & 1667.99 & 10.54 & 158.25 \\
Model~12 & Cycle 2 & 3169.30 & 38.53 & 82.26  \\
\hline
\end{tabular}%
}
\end{table*}

The Applegate and Lanza calculations agree most clearly for the lower-amplitude signal corresponding to the longer-period cycles in LiTE solutions of the Model~8 in the M3.5~V donor case, for which both mechanisms are energetically feasible. For the remaining cases, the Lanza model is generally more restrictive than the Applegate formalism, especially for Model~12 and for the cooler M7~V donor assumption. Thus, the two approaches support magnetic activity most consistently only for the low-amplitude periodic signal in Model~8 corresponding to the longer-period LiTE solution.

\subsection{Azimuthal Dynamo Waves}

To evaluate the feasibility of the Azimuthal Dynamo Wave (ADW) mechanism as the primary driver of the observed eclipse timing variations (ETVs), we estimated the expected theoretical ETV amplitudes using an analytical scaling framework, which is implemented in \texttt{mamc}. Assuming the system has reached tidal synchronization, the secondary star's rotation period is fixed to the binary orbital period ($P_{orb} \simeq 0.136$ days), yielding a linear rotational velocity of $125.92 \text{ km/s}$ and an angular rotation rate roughly 180 times the solar value. In this highly rapid rotation regime, an $\alpha^2$ dynamo is expected to dominate, natively producing strong, azimuthally migrating non-axisymmetric magnetic fields. To approximate the resulting non-axisymmetric density perturbations, we adopted the baseline inertia tensor variations ($\Delta I_{xx}$, $\Delta I_{yy}$, $\Delta I_{zz}$) from the most rapidly rotating fully convective 3D MHD model available in the current literature (Model C at $30~\Omega_\odot$ of \citealt{navarrete2026}).  These variations in the principal moments of inertia were mapped to the variation in the non-axisymmetric quadrupole moment in the orbital plane using the linear substitution $\Delta Q_{xx} = \Delta I_{xx} - \frac{1}{3}(\Delta I_{xx} + \Delta I_{yy} + \Delta I_{zz})$. The theoretically derived $\Delta Q_{xx}$ was then scaled by the binary separation ($a = 1.14~R_\odot$), the active star's mass ($M_2 = 0.30~M_\odot$), and the empirically observed modulation periods to predict the semi-amplitude of the timing variations via the analytical approximation given here in Equation-\ref{eq:adw} (and in Equation 24 of \citealt{navarrete2026}).

\begin{equation}
    O-C = \frac{9}{2\pi} \frac{\Delta Q_{xx}}{a^2 M_2} P_{mod}
\label{eq:adw}
\end{equation}

Applying this framework yields expected theoretical ETV amplitudes of $34.25\text{ s}$ for the $10.54\text{-year}$ cycle and $125.19\text{ s}$ for the $38.53\text{-year}$ cycle. These theoretical limits successfully encompass and are in strong agreement with the empirical ETV semi-amplitudes ($23.50\text{ s}$ and $93.77\text{ s}$, respectively) extracted from two-body Keplerian fits. This demonstrates that the ADW mechanism provides a physically viable and energetically consistent explanation for the system's observed timing variations, particularly when accounting for the inherent variance introduced by the non-zero eccentricities ($e = 0.09$ and $0.40$) of the empirical models. 

Although the secondary star in our system rotates at an extreme rate ($\sim180~\Omega_\odot$), observational evidence from M dwarfs suggests that magnetic activity and overall dynamo strength saturate at moderately high rotation rates. To evaluate the ADW mechanism within this likely saturated regime, we performed a sanity check using the outputs of the most rapidly rotating MHD simulation available (Model C, $30~\Omega_\odot$; Figure A.2 in \citealt{navarrete2026}) as a proxy. In this model, $Q_{xx}$ fluctuates between $-2.475 \times 10^{43}$ and $-2.455 \times 10^{43}$ kg m$^2$, yielding a variation amplitude ($\Delta Q_{xx}$) of approximately $20 \times 10^{40}$ kg m$^2$. This demonstrates that even at a three-times higher rotation rate than the conservative 10~$\Omega_{\odot}$, the ADW mechanism still generates sufficient quadrupole moment variation to physically account for the observed timing variations.

\section{Summary}

We have presented a comprehensive eclipse timing variation analysis of the SW~Sex-type nova-like cataclysmic variable DW~Ursae~Majoris within this study, based on a dataset of 924 primary minimum times spanning more than four decades. The dataset combines times of minimum light compiled from the literature with new measurements obtained from ground-based observations at the Ankara University Kreiken  Observatory (T80) and the National Observatories of T\"urkiye (TUG100), and from TESS short-cadence (120\,s) photometry acquired in Sectors 21, 48, and 75. Eclipse timings were determined using the widely-used \citet{kwee1956} method, and the analysis was carried out with respect to the reference ephemeris of \citet{demir2023}, which we revised by using the linear part of the preferred model fit.

To identify the origin of the observed timing variations in the ETV diagram of DW UMa, a total of 14 models were tested in a systematic hierarchy, progressing from a linear ephemeris through models incorporating a quadratic term and up to three LiTE components, with both circular and eccentric companion orbits examined. Model selection was based on $\chi^2$, $\chi^2_{\nu}$, AIC, BIC, and the RMS of the timing residuals. The statistically best-fitting model (Model~10, \textit{Lin+2LiTE} with free eccentricities) was rejected on physical grounds owing to an extreme inner eccentricity of $e \simeq 0.99$. The physically preferred solution was identified as Model~12 (\textit{Lin+Q+2LiTE}), which yields a lower RMS of 34.14\,s and 
more plausible orbital parameters on physical grounds for the two companions, designated DW~UMa\,b and DW~UMa\,c, with orbital periods of $10.54 \pm 0.05$\,yr and $38.53 \pm 0.33$\,yr, respectively.

The dynamical viability of all multi-body models was assessed through direct N-body integrations and two-dimensional parameter-space stability searches using the \texttt{REBOUND} package. All best-fit configurations were found to be dynamically unstable, with ejection timescales ranging from $\sim10^{5}$ to 
$\sim10^{7}$\,days. Stability searches confirmed that no model possesses a stable region near its best-fit solution; where limited stable zones exist, they require parameter deviations of $5\sigma$--$12\sigma$ from the posterior medians. These results demonstrate that a purely multi-planet interpretation of 
the ETV signal in DW~UMa is not dynamically supported.

Given the dynamical instability of the multi-body solutions, we investigated magnetic activity in the M-type donor star, adopting an M3.5–M7 spectral range, as an alternative explanation for the cyclic ETVs. Energetic evaluations of the Applegate \citep{Volschow2016} and Lanza \citep{lanza2020} mechanisms across our two-component LiTE models (Model 8 and Model 12) reveal that their feasibility depends sensitively on the adopted ETV amplitudes and donor luminosities, suggesting they may only partially account for the observed variations. In contrast, the Azimuthal Dynamo Wave (ADW) framework \citep{navarrete2026} provides a highly robust and energetically consistent explanation; the theoretically derived changes in the non-axisymmetric quadrupole moment yield predicted $O-C$ semi-amplitudes that comfortably exceed those observed. Crucially, the quasi-periodic and chaotic nature inherent to the ADW mechanism naturally replicates the complex, seemingly eccentric multi-companion signatures found in our competitive ETV models, supporting a magnetic origin for the timing modulations in DW UMa.

The quadratic term in the preferred Model~12 (and its variant for circular orbits, Model~8) indicates an increase in the orbital period in the observational window of more than forty years. Although it can be a segment of a longer-period variation, rather than speculating, we attribute this secular trend to mass transfer. Since the quadratic term is found to be positive in both models (upward parabola), the direction of the transfer is from the less massive secondary towards the white dwarf primary. The rate of the transfer is calculated to be $\Delta M =(7.44 \pm 4.09) \times 10^{-9} M_{\odot} / \text{yr}^{-1}$, which is in the range expected from SW~Sex-type cataclysmic binaries \citep{rappaport1983} assuming all the mass expelled by the donor is accreted by a disk surrounding the white dwarf primary. 

Crucially, magnetized stellar winds from the active secondary can provide the magnetic braking engine required to sustain this high mass transfer rate, while simultaneously driving the magnetic activity cycles that modulate the short-term ETV signal. While our results strongly favor a magnetic origin over unstable multi-planet configurations, we cannot definitively rule out a hybrid scenario where both magnetic activity and a stable, long-period light-time effect act together to shape the complex ETV diagram. Because the coplanar and inclined multi-planet configurations capable of reproducing the full timing residuals are dynamically untenable due to rapid orbital disruption, a purely planetary origin for all observed cyclic components cannot be maintained. However, while our results rule out these specific multi-planet architectures, they do not preclude a hybrid scenario where a circumbinary companion coexists with, and is modulated by, intrinsic magnetic activity in the donor star. Conversely, alternative geometric mechanisms such as apsidal motion can be firmly rejected, as the strong tidal interactions inherent to this very short-period cataclysmic variable ensure a strictly circularized orbit.

Taken together, the ETV, dynamical, and magnetic-activity analyses indicate that the observed timing modulations of DW UMa are more plausibly explained by magnetic activity than by the specific multi-companion configurations inferred from the LiTE fits. Continued eclipse-timing observations will test whether the long-period modulation remains coherent and whether its amplitude and phase evolve in a manner consistent with magnetic activity. More broadly, the present results demonstrate that statistically competitive multi-LiTE solutions should not be interpreted as circumbinary companions without comparison against alternative physical mechanisms and independent dynamical-stability tests.

\section*{Data Availability}

The timing data (times of light minima) underlying this work, including the newly measured eclipse minima timings derived from the TESS light curves and our own observations, as well as the comprehensive compilation of historical minima timings gathered from the literature, will be made available as part of the article's online supplementary material and will be hosted online at the CDS/VizieR repository. The publicly available TESS data sets analysed in this study were obtained from the Mikulski Archive for Space Telescopes (MAST)\footnote{https://mast.stsci.edu/portal/Mashup/Clients/Mast/Portal.html}. 

\section*{Acknowledgements}

We gratefully acknowledge the support by The Scientific and Technological Research Council of Turkey (T\"UB\.{I}TAK) with the project 122F358. In this study, some of the photometric data obtained within the project numbered 25ATUG100-3010, carried out using the TUG100 telescope at the Bak{\i}rl{\i}tepe / Antalya site of the T\"urkiye National Observatories, and we would like to thank their staff for their invaluable contributions. Some of the photometric data in this study were obtained with the T80 telescope at the Ankara University Astronomy and Space Sciences Research and Application Center (Kreiken Observatory) with the project numbers 23A.T80.05 and 24C.T80.05. Some of the data presented in this paper were obtained from the The Mikulski Archive for Space Telescopes (MAST). STScI is operated by the Association of Universities for Research in Astronomy, Inc., under NASA contract NAS5-26555. Support for MAST for non-HST data is provided by the NASA Office of Space Science via grant NAG5-7584 and by other grants and contracts.



\bibliographystyle{mnras}
\bibliography{dwuma} 




\appendix

\section{Light Curves}

\begin{figure}
    \centering
\includegraphics[width=0.98\columnwidth]{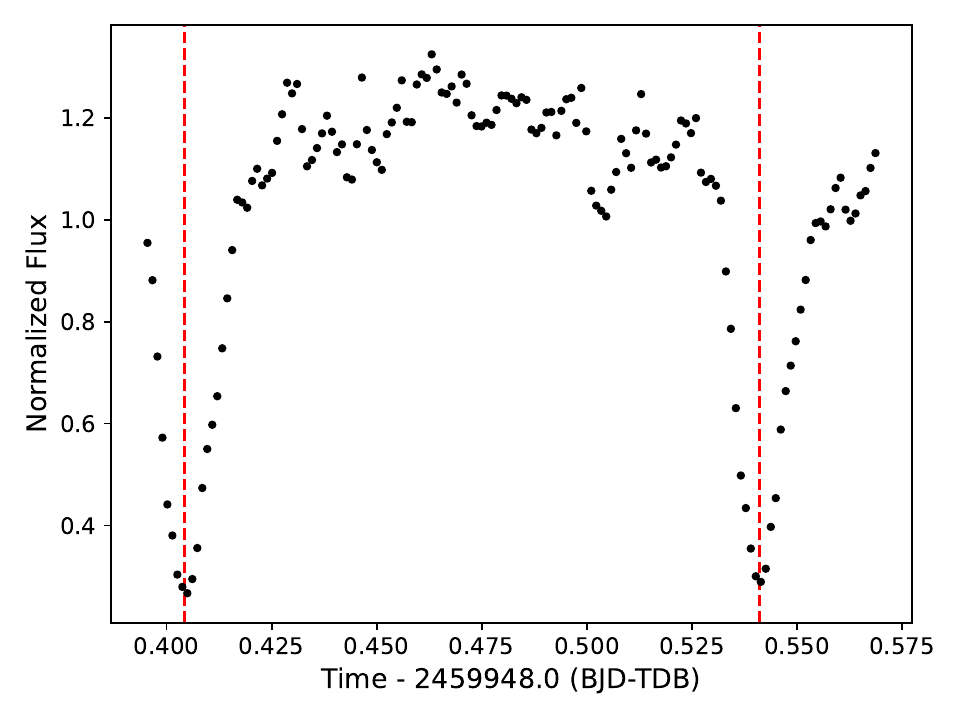}
    \caption{The light curve obtained with the T80 telescope at AUKR on 2023 March 1 in SDSS-$g^{\prime}$ (data points with error bars) and the minimum time derived from it (dashed vertical line.)}
    \label{fig:lc01}
\end{figure}

\begin{figure}
    \centering
\includegraphics[width=0.98\columnwidth]{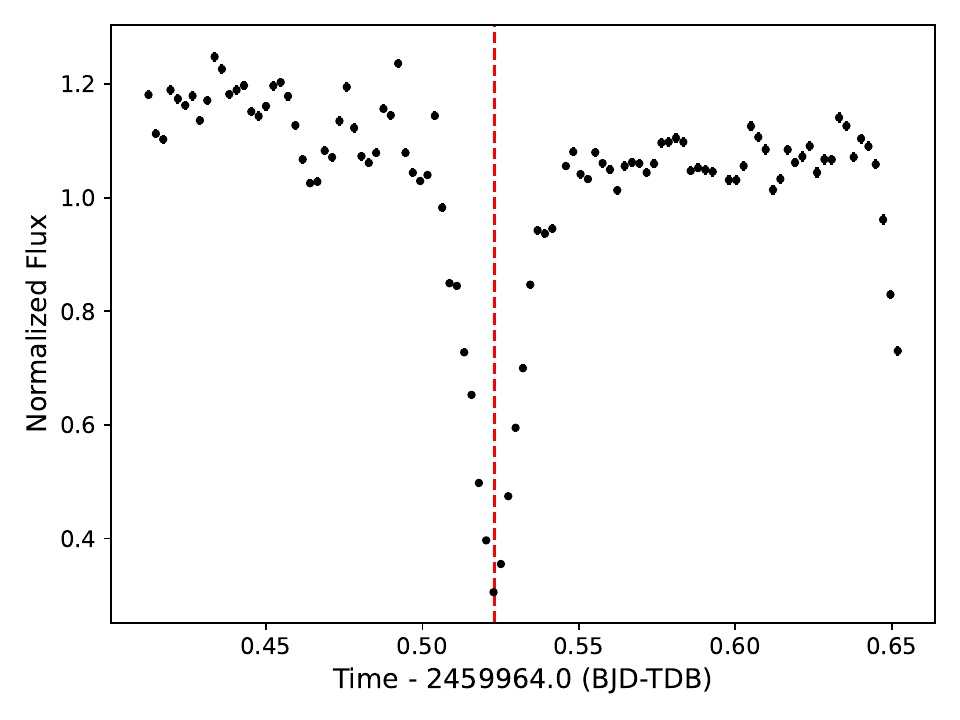}
    \caption{The same as Fig.\ref{fig:lc01} only for the light curve obtained on 2023 January 19 in SDSS-$i^{\prime}$.}
    \label{fig:lc02}
\end{figure}

\begin{figure}
    \centering
\includegraphics[width=0.98\columnwidth]{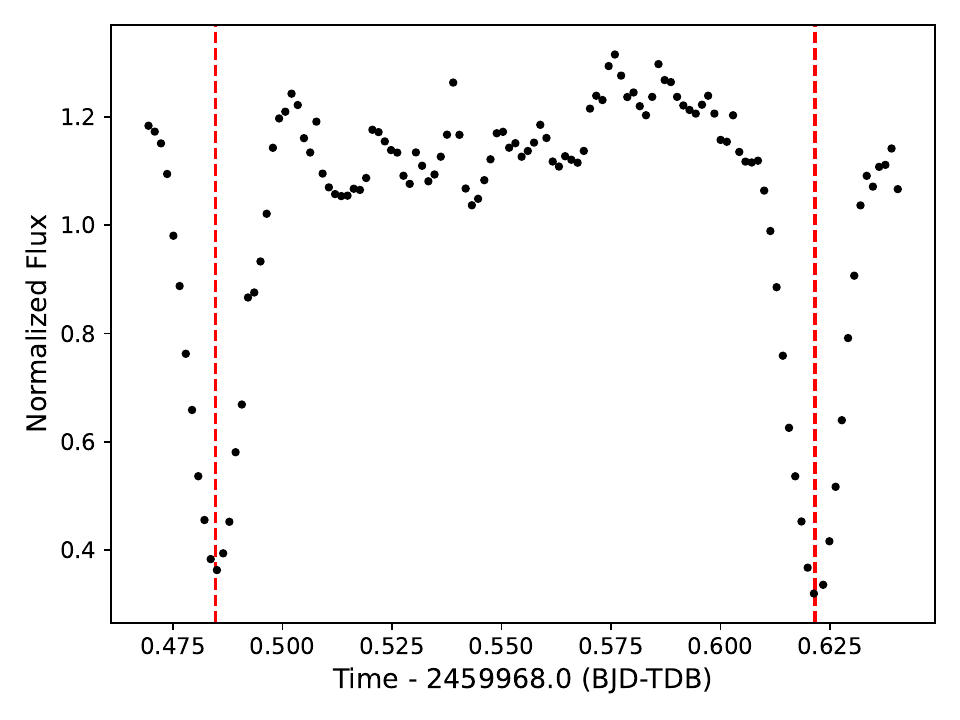}
    \caption{The same as Fig.\ref{fig:lc01} only for the light curve obtained on 2023 January 23 in SDSS-$r^{\prime}$.}
    \label{fig:lc03}
\end{figure}

\begin{figure}
    \centering
\includegraphics[width=0.98\columnwidth]{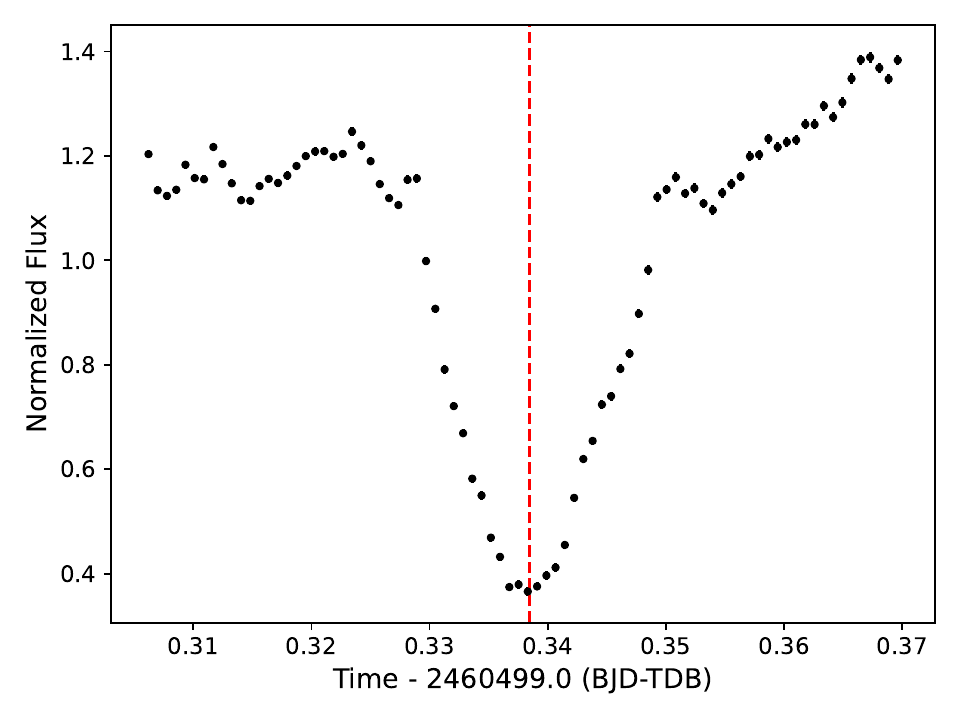}
    \caption{The same as Fig.\ref{fig:lc01} only for the light curve obtained on 2024 July 7 without a filter.}
    \label{fig:lc04}
\end{figure}

\begin{figure}
    \centering
\includegraphics[width=0.98\columnwidth]{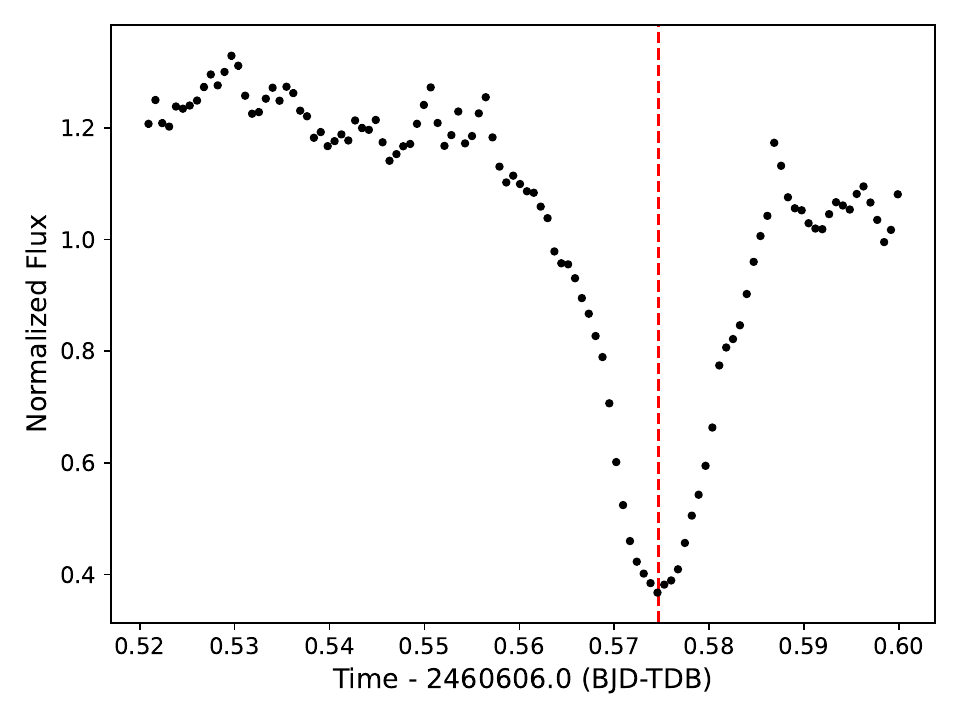}
    \caption{The same as Fig.\ref{fig:lc01} only for the light curve obtained on 2024 October 22 without a filter.}
    \label{fig:lc05}
\end{figure}

\begin{figure}
    \centering
\includegraphics[width=0.98\columnwidth]{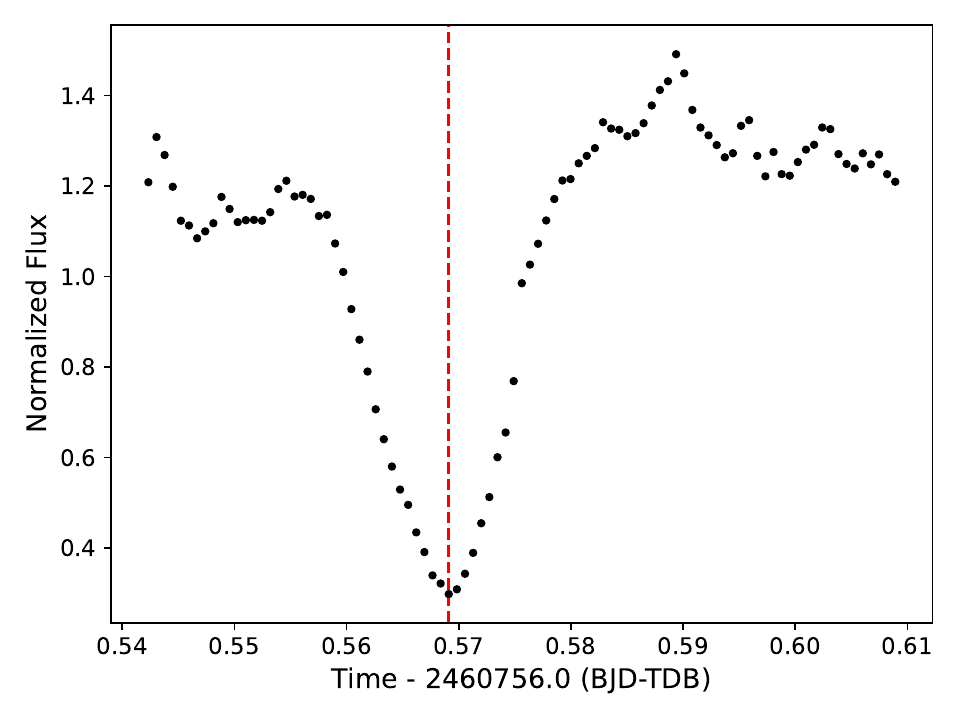}
    \caption{The same as Fig.\ref{fig:lc01} only for the light curve obtained with TUG100 telescope on 2025 March 21 in SDSS-$g^{\prime}$.}
    \label{fig:lc06}
\end{figure}

You can find the light curves obtained within this study in Fig~\ref{fig:lc01}-\ref{fig:lc06}, from which the minima timings in Table~\ref{tab:minima_times} were measured.

\newpage

\section{Corner Plot of the Preferred ETV Model}

\begin{figure*}
    \centering
\includegraphics[width=0.995\textwidth]{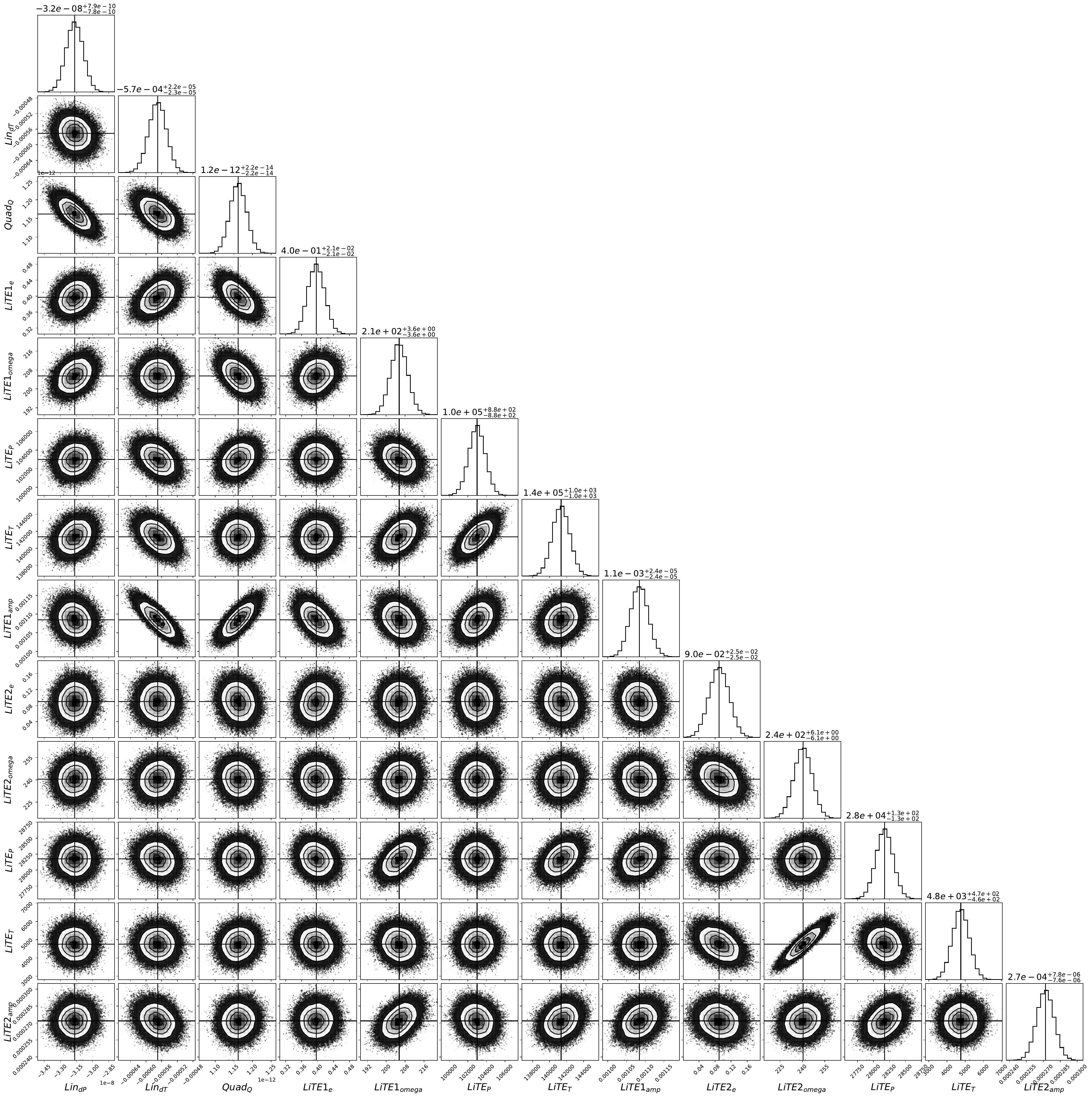}
    \caption{Posterior probability distributions and two-dimensional correlation contours for the preferred ETV Model~12.}
    \label{fig:corner_plot_model12}
\end{figure*}

\bsp	
\label{lastpage}
\end{document}